\documentclass[aps,prl,reprint,superscriptaddress,amsmath,amssymb,nofootinbib]{revtex4-2}
\usepackage[T1]{fontenc}
\usepackage{amsmath,amssymb,bm,mathtools}
\usepackage{graphicx}
\usepackage{xcolor}
\usepackage{float}
\usepackage{hyperref}
\hypersetup{colorlinks=true,linkcolor=blue,urlcolor=blue,citecolor=magenta}
\begin{document}

\title{Charged Colloidal Crystals as a Third Soft-Matter Brazovskii Platform}

\author{Hao Wu}
\email{wuhao@ucas.ac.cn}
\affiliation{Zhejiang Key Laboratory of Soft Matter Biomedical Materials, Wenzhou Institute, University of Chinese Academy of Sciences, Wenzhou, Zhejiang 325000, China}

\begin{abstract}
The Brazovskii mechanism describes fluctuation-induced first-order transitions associated with soft modes on a finite-wave-vector shell. Here we derive a Gaussian shell-softening kernel for charged colloidal crystals from screened electrostatic softening and nonlocal elastic rigidity, using the scalar dilation field $\theta=\nabla\cdot\mathbf u$ as the order parameter. A finite-range central-force lattice supplies the positive strain-gradient term, and Gaussian integration of the electrostatic field supplies the screened softening term. The kernel reaches its Gaussian spinodal at $\xi_c=(1+\sqrt{\gamma})^2$ and yields the onset period $L\approx2\pi\sqrt{\ell\lambda_D}$. The structure-factor width scales as $(\xi_c-\xi)^{1/2}$; a full-kernel numerical fit over a finite interval gives exponent $0.502$. The same kernel predicts a Fisher--Widom boundary and explicit oscillation and decay wave vectors. Peak position, peak width, and real-space decay are therefore related experimental probes of one microscopic action. Since particle charge, ionic strength, and lattice interactions provide distinct controls, these results establish charged colloidal crystals as a third soft-matter Brazovskii platform alongside liquid crystals and block copolymers.
\end{abstract}

\maketitle

Finite-wavelength ordering connects microscopic interactions to mesoscale periodicity. Brazovskii's theory treats soft modes on a shell $|\mathbf q|=q_c\neq0$, rather than at $q=0$, and shows how shell fluctuations can replace a mean-field continuous transition by a first-order transition \cite{Brazovskii1975,HohenbergSwift1977,HohenbergSwift1995}. The importance of this mechanism extends beyond the transition itself: the shell controls a scattering peak, its approach to criticality, and the spatial decay of correlations. Establishing a finite-$q$ soft shell in a new material class consequently provides both a microscopic route to modulated order and a direct setting in which scattering can test fluctuation physics.

Two soft-matter settings provide the principal comparison. Liquid-crystal descriptions use orientational fields and elastic susceptibilities for cholesteric blue phases and related modulated structures \cite{BrazovskiiDmitriev1976,Englert2000,Selinger2022}. In block copolymers, chain connectivity and block incompatibility generate a finite wavelength in the random-phase approximation, and the Brazovskii analysis gives a fluctuation-induced order--disorder transition \cite{Leibler1980,FredricksonHelfand1987}; small-angle neutron scattering has been compared with that prediction \cite{Bates1988}. These successes raise a broader materials question: can shell softening be realized through a scalar elastic field whose screening length and stiffness are separately tunable? Such a realization would connect the universal shell mechanism to experimentally accessible electrostatic and mechanical parameters rather than to orientational order or polymer connectivity.

Charged colloidal crystals provide the required ingredients. Their lattice order has long been established \cite{Pieranski1983}, and Yukawa models and synchrotron x-ray scattering have connected screened interactions with their phase behavior and crystal structure \cite{Robbins1988,Sirota1989}. Screened-charge theory relates particle charge and ionic strength to osmotic pressure and bulk modulus \cite{Alexander1984}, while measurements along the melting line connect effective charge with phase behavior and elasticity \cite{Shapran2006}. Continuum studies further show that electrostatic coupling produces local elastic dilation and renormalizes lattice response \cite{WuEPL2024,WuCTP2025}. Recent extensions determine direction-dependent long-wavelength acoustic stability in anisotropic elastic backgrounds \cite{WuAnisotropic2026} and demonstrate an ultraviolet instability at $\xi=1$ in the minimal gradient-free model \cite{WuNonDLVO2026}. The latter analysis explicitly motivates strain-gradient regularization for a modulated phase. The underlying electrostatic action is consistent with the Poisson--Boltzmann formulation \cite{PodgornikAndelman2021}. These studies make it natural to ask whether electrostatic--elastic coupling can produce an entire soft shell, rather than only modify uniform or short-wavelength elastic response.

Here we supply the gradient regularization from a finite-range lattice and derive the resulting shell from a microscopic action. Nonlocal lattice elasticity penalizes rapid variations of dilation, whereas screened electrostatics softens finite-wavelength dilation. Their competition yields a kernel governed by only two dimensionless parameters, $\gamma$ and $\xi$. Three measurable consequences follow from the same kernel: an onset period set by the geometric mean of screening and elastic gradient lengths, a square-root critical peak width, and a crossover from monotonic to oscillatory correlations. These are linked predictions, not independent phenomenological inputs. They provide a consistency test for the microscopic mechanism and a means to connect scattering measurements with elastic and electrostatic control parameters. On this basis, charged colloidal crystals extend Brazovskii physics to scalar lattice dilation and offer a third soft-matter platform for studying finite-wavelength fluctuations and the resulting transition.

\paragraph{Microscopic elastic contribution.}
For particles at Bravais positions $\mathbf R$ with small displacements $\mathbf u(\mathbf R)$, define $\Phi_{ij}(\mathbf s)=\partial_i\partial_jV(s)$ for a finite-range central potential $V(s)$. The longitudinal dynamical matrix is
\begin{align}
D_{ij}(\mathbf q)&=\sum_{\mathbf s}\Phi_{ij}(\mathbf s)
\left(1-e^{i\mathbf q\cdot\mathbf s}\right),\nonumber\\
D_L(q)&=\frac{q_iq_j}{q^2}D_{ij}(\mathbf q)
=A_2q^2+A_4q^4+O(q^6).
\label{eq:dynamical}
\end{align}
Inversion symmetry removes odd powers. Mechanical stability gives $A_2>0$, and the repulsive finite-range potentials considered here give $A_4>0$. Since $\theta_{\mathbf q}=i\mathbf q\cdot\mathbf u_{\mathbf q}$, identifying $A_2=K$ and $A_4=\kappa$ gives
\begin{align}
F_{\rm harm}^L={}&\int\mathrm d^3x
\left[\frac K2\theta^2+\frac\kappa2(\nabla\theta)^2
+O(\nabla^4)\right],\nonumber\\
&\ell^2=\frac{\kappa}{\beta K}.
\label{eq:elastic}
\end{align}
Thus $\ell$ is the elastic gradient length obtained from the longitudinal lattice spectrum.

\begin{figure}[!t]
\centering
\includegraphics[width=0.98\columnwidth]{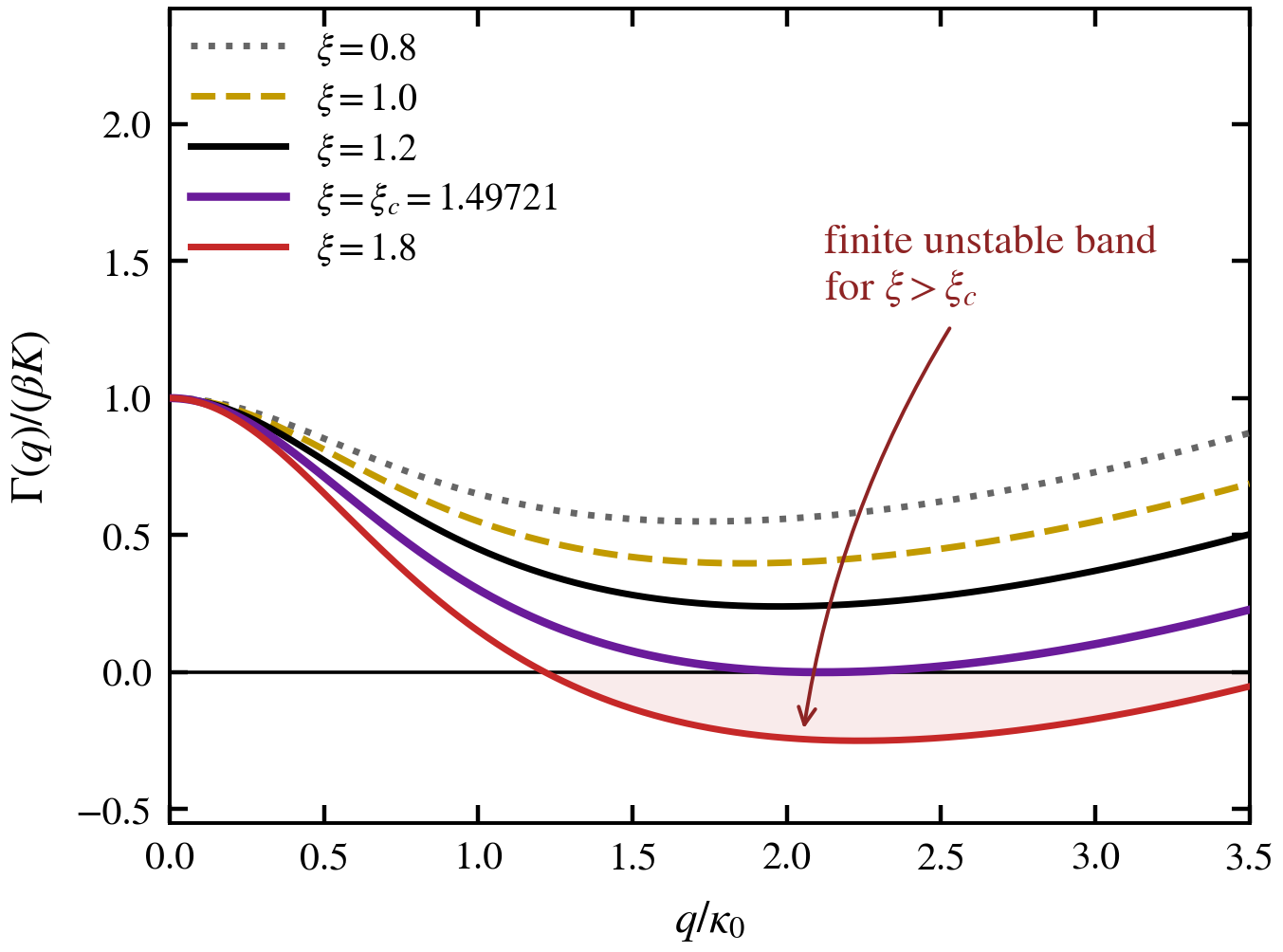}
\caption{Reduced kernel for $\gamma=0.05$. The critical coupling is $\xi_c=1.4972135955$. For $\xi=1.8>\xi_c$, the shaded negative interval is bounded at both ends by the positive large-$q$ gradient term.}
\label{fig:modulus}
\end{figure}

\paragraph{Electrostatic integration.}
The longitudinal action is
\begin{align}
S={}&\int\mathrm d^3x\Big[-\frac{\beta\epsilon}{2}(\nabla\phi)^2
+\frac{\beta K}{2}\theta^2+\frac\kappa2(\nabla\theta)^2\nonumber\\
&-2n_0\cosh(g_1\phi+g_2\theta)\Big],
\quad g_1=\beta e_0,\quad g_2=\beta v_0K.
\label{eq:action}
\end{align}
Expanding $\cosh X=1+X^2/2+O(X^4)$, making the contour deformation $\phi=i\psi$, and integrating the nonuniform electrostatic modes give
\begin{align}
S_{\rm eff}={}&\frac12\int_{\mathbf q}
\left[B_q+\frac{(2n_0g_1g_2)^2}{A_q}\right]
|\tilde\theta_{\mathbf q}|^2,\nonumber\\
&A_q=\beta\epsilon q^2+2n_0g_1^2,\qquad
B_q=\beta K+\kappa q^2-2n_0g_2^2.
\label{eq:Seff}
\end{align}
Global electroneutrality removes the uniform charge fluctuation, and the shifted Gaussian integral is independent of $\theta$. Define
\begin{equation}
\kappa_0^2=\frac{2n_0g_1^2}{\beta\epsilon},\qquad
\xi=\frac{2n_0g_2^2}{\beta K}=2\beta n_0v_0^2K,\qquad
\gamma=\kappa_0^2\ell^2.
\label{eq:parameters}
\end{equation}
Combining the two electrostatic terms in Eq.~\eqref{eq:Seff} then yields the reduced kernel
\begin{equation}
\frac{\Gamma(q)}{\beta K}
=1+\gamma\left(\frac q{\kappa_0}\right)^2
-\xi\frac{q^2}{q^2+\kappa_0^2}.
\label{eq:kernel}
\end{equation}
It satisfies $\Gamma(0)=\beta K$ and grows as $\gamma q^2$ at large $q$. Figure~\ref{fig:modulus} shows the resulting stable, critical, and unstable families; the positive gradient term bounds the unstable interval at large wave vectors.

\paragraph{Shell minimum and spinodal.}
In terms of $x=q^2/\kappa_0^2$, write the kernel in Eq.~\eqref{eq:kernel} as $f(x)=1+\gamma x-\xi x/(1+x)$. Since $f'(x)=\gamma-\xi/(1+x)^2$ and $f''(x)=2\xi/(1+x)^3$, the minimum remains at $q=0$ for $\xi\leq\gamma$. For $\xi>\gamma$, the interior minimum and its value are
\begin{align}
x_*&=\sqrt{\xi/\gamma}-1,\qquad
q_c=\kappa_0\sqrt{\sqrt{\xi/\gamma}-1},\nonumber\\
\tau&\equiv f(x_*)=1-(\sqrt\xi-\sqrt\gamma)^2.
\label{eq:minimum}
\end{align}
The condition $\tau=0$ gives the Gaussian spinodal and critical shell position
\begin{equation}
\xi_c=(1+\sqrt\gamma)^2,\qquad
x_c=1/\sqrt\gamma,\qquad q_c=\kappa_0\gamma^{-1/4}.
\label{eq:critical}
\end{equation}
At $\xi=\xi_c$, the kernel factorizes as $f(x)=(\sqrt\gamma x-1)^2/(1+x)$, proving a nonnegative kernel with a quadratic zero in $x$. At onset, $\lambda_D=\kappa_0^{-1}$ and hence $L=2\pi/q_c\approx2\pi\gamma^{1/4}/\kappa_0=2\pi\sqrt{\ell\lambda_D}$. Thus the selected period depends on both electrostatic screening and nonlocal elasticity.

\begin{figure*}[!t]
\centering
\includegraphics[width=0.98\textwidth]{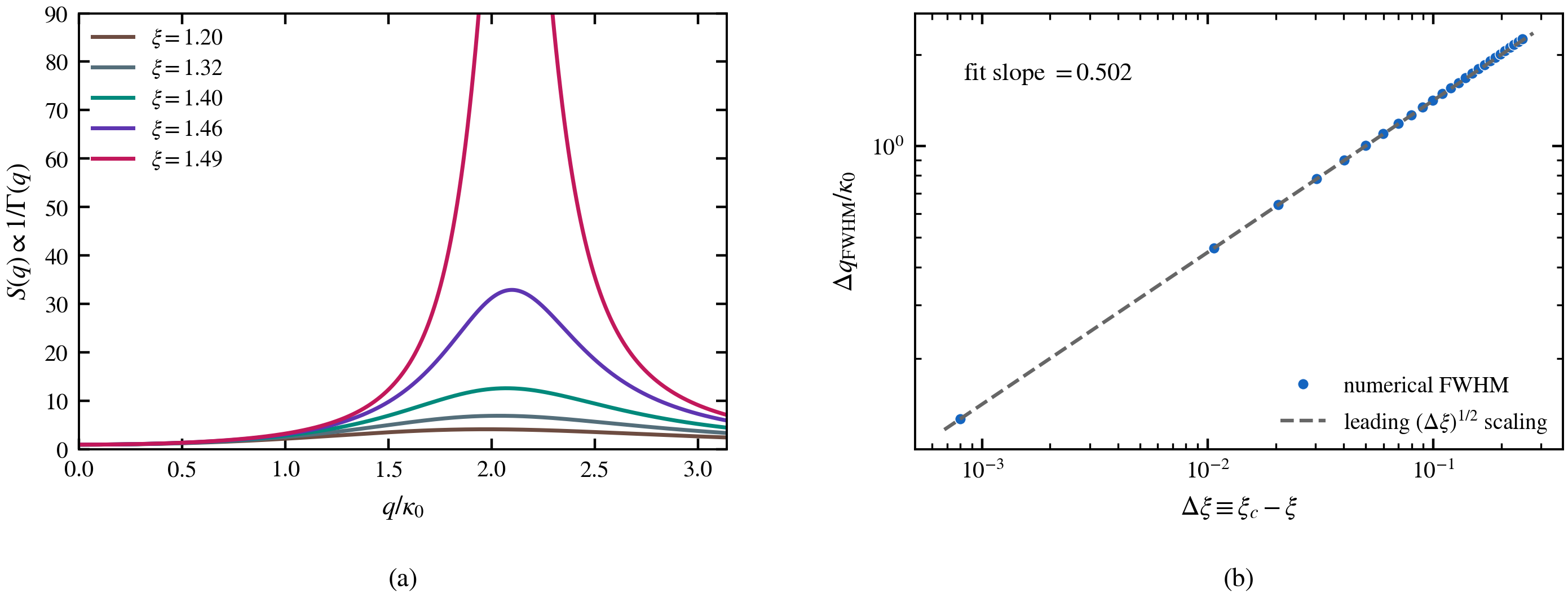}
\caption{Structure-factor peaks and their full widths for $\gamma=0.05$. (a) $S(q)\propto1/\Gamma(q)$ at the indicated couplings. (b) Full widths obtained from Eq.~\eqref{eq:kernel}; the log--log fit gives slope $0.502$, and the dashed line shows the leading critical scaling in Eq.~\eqref{eq:theoryfwhm}, with exponent $1/2$.}
\label{fig:Sq}
\end{figure*}

\begin{figure*}[!t]
\centering
\includegraphics[width=0.98\textwidth]{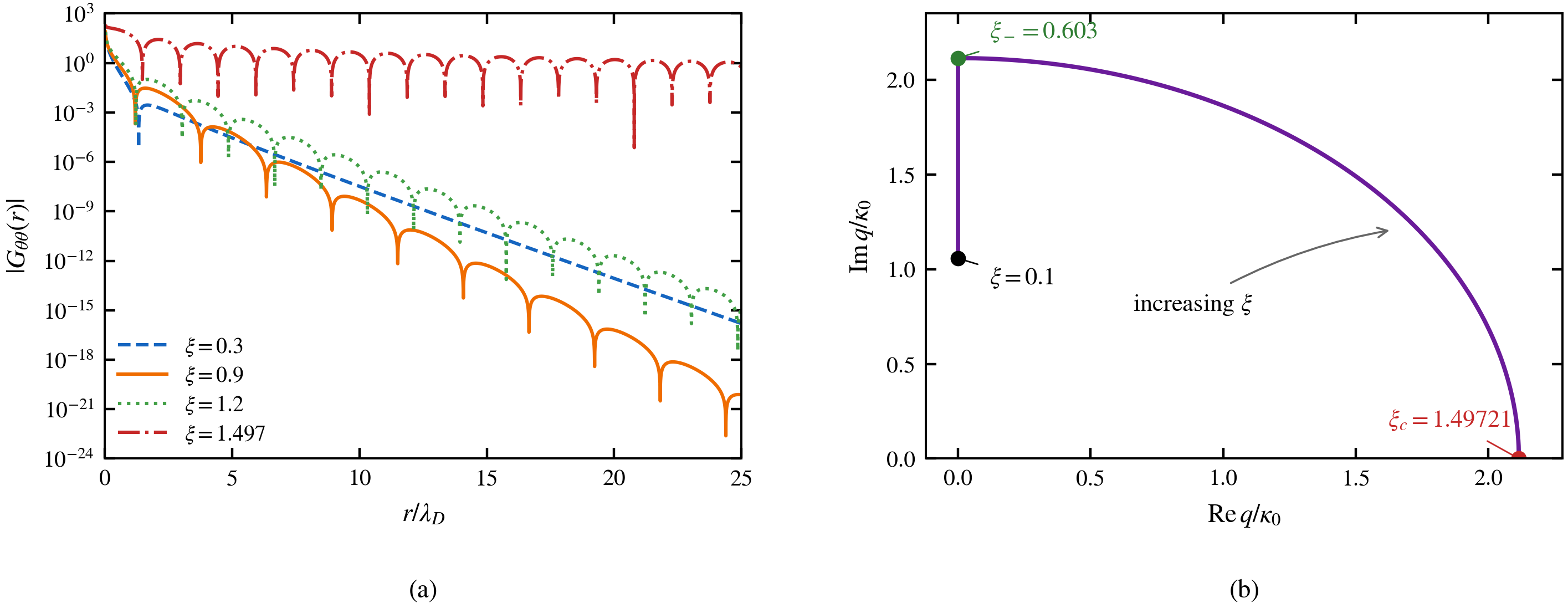}
\caption{Correlation decay and pole trajectory for $\gamma=0.05$. (a) Absolute correlation obtained from the exact two-pole residue sum at $\xi=0.3$, $0.9$, $1.2$, and $1.497$. (b) Dominant pole in the complex $q/\kappa_0$ plane; the vertical segment ends at $\xi_-=0.602786$, and the curved segment ends at $\xi_c=1.4972135955$, where $\operatorname{Im}q=0$ and $\operatorname{Re}q=q_c$.}
\label{fig:poles}
\end{figure*}

\paragraph{Numerical and theoretical peak-width exponents.}
Figure~\ref{fig:Sq}(a) shows the Gaussian structure-factor peaks, $S(q)\propto1/\Gamma(q)$. Near the minimum, write $f(x)\simeq\tau+a(x-x_*)^2$, where $a=f''(x_*)/2=\gamma^{3/2}/\sqrt\xi$. The numerical widths in Fig.~\ref{fig:Sq}(b) instead use the full kernel in Eq.~\eqref{eq:kernel}. With $p=q/\kappa_0$ and $\Delta\xi=\xi_c-\xi$, the half-maximum roots and their log--log fit are defined by
\begin{align}
f(p_\pm^2;\xi)&=2\tau,\qquad p_-<p_c<p_+,\nonumber\\
\frac{\Delta q_{\rm FWHM}}{\kappa_0}&=p_+-p_-,\nonumber\\
\log_{10}(\Delta q_{\rm FWHM}/\kappa_0)
&=b+n\log_{10}\Delta\xi.
\label{eq:numericfwhm}
\end{align}
The original 26 abscissae comprise $\Delta\xi=8\times10^{-4}$ and 25 evenly spaced values from $0.01065654$ to $0.24721348$. An unweighted least-squares fit gives $n=0.50243354$ and $b=0.65561812$, hence the reported slope $0.502$.

For the quadratic expansion, half maximum requires $f(q)=2\tau$, so $|q^2-q_c^2|=\kappa_0^2\sqrt{\tau/a}$. Using $q^2-q_c^2\simeq2q_c(q-q_c)$ on both sides of the peak, expanding $\tau=\Delta\xi/(1+\sqrt\gamma)+O(\Delta\xi^2)$, and substituting the critical values gives
\begin{equation}
\Delta q_{\rm FWHM}\simeq\frac{\kappa_0}{\sqrt\gamma}(\xi_c-\xi)^{1/2}.
\label{eq:theoryfwhm}
\end{equation}
The asymptotic exponent is therefore exactly $1/2$. The numerical value differs by $0.00243$ because it is obtained over a finite interval with the full kernel rather than with only the leading critical expansion. This distinction makes the numerical result a quantitative test of the full kernel, while the analytical result identifies its exact critical scaling.

\paragraph{Correlation poles.}
The same kernel also determines the real-space correlation function,
\begin{equation}
G_{\theta\theta}(r)
=\frac1{2\pi^2r}\int_0^\infty\mathrm dq\,\frac{q\sin(qr)}{\Gamma(q)}.
\label{eq:correlation}
\end{equation}
With $z=q^2/\kappa_0^2$, the pole condition and the nearest oscillatory poles are
\begin{align}
&\gamma z^2+(1+\gamma-\xi)z+1=0,\nonumber\\
&q_R=\frac{\kappa_0}{2\sqrt\gamma}\sqrt{\xi-\xi_-},\qquad
q_I=\frac{\kappa_0}{2\sqrt\gamma}\sqrt{\xi_c-\xi},
\label{eq:poles}
\end{align}
where $\xi_-=(1-\sqrt\gamma)^2$ and $q=\pm q_R+iq_I$. The discriminant of the quadratic is $(\xi-\xi_c)(\xi-\xi_-)$. For $\xi<\xi_-$, the poles lie on the imaginary axis and the decay is monotonic. For $\xi_-<\xi<\xi_c$, the correlation contains $e^{-q_Ir}e^{\pm iq_Rr}/r$. The departure from the imaginary axis at $\xi_-$ identifies the Fisher--Widom boundary \cite{FisherWidom1969,Evans1994}, also found in other fluids with competing interactions \cite{Ciach2013}. Figure~\ref{fig:poles}(a) evaluates the exact two-pole residue sum with a common arbitrary normalization. Figure~\ref{fig:poles}(b) then follows the dominant pole through this crossover. At $\xi_c$, $q_I=0$ and $q_R=q_c$, directly connecting the oscillation wave vector with the static scattering peak.

\begin{figure}[H]
\centering
\includegraphics[width=0.98\columnwidth]{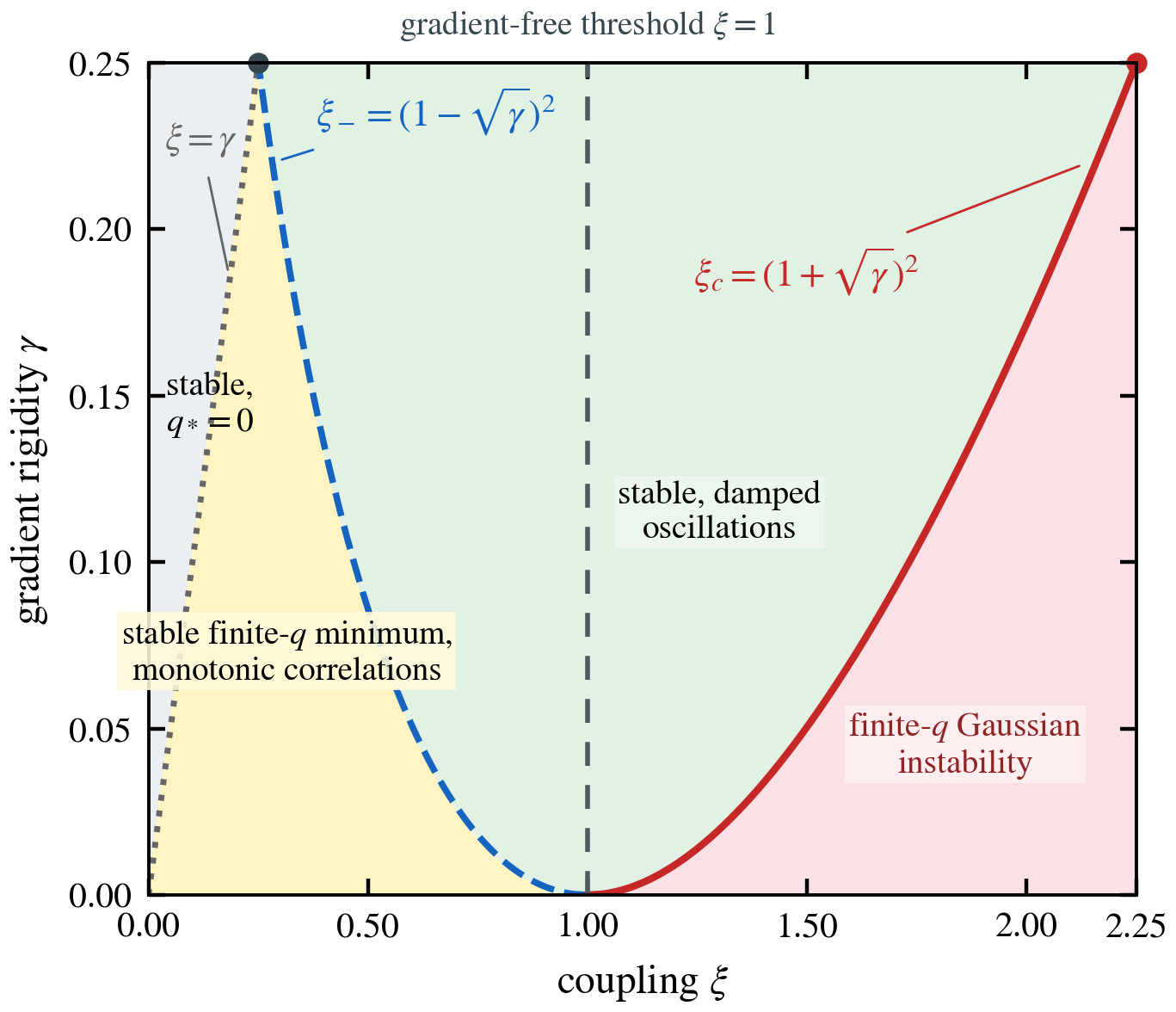}
\caption{Gaussian phase map extended to $\gamma=0.25$ and $\xi=2.25$. The gray and blue boundaries meet at $(0.25,0.25)$, and the red spinodal reaches $(2.25,0.25)$. Region boundaries follow $\xi=\gamma$, $\xi_-=(1-\sqrt\gamma)^2$, and $\xi_c=(1+\sqrt\gamma)^2$.}
\label{fig:phasemap}
\end{figure}

\paragraph{Gaussian phase map.}
Three boundaries appear in Fig.~\ref{fig:phasemap}: the minimum-onset line $\xi=\gamma$, the Fisher--Widom line $\xi_-$, and the spinodal $\xi_c$. For $0<\gamma<1/4$, their ordering is $\gamma<\xi_-<\xi_c$. The map separates a stable $q_*=0$ phase, a stable finite-$q$ minimum with monotonic correlations, stable damped oscillations, and a finite band of Gaussian instability. The vertical line $\xi=1$ is the gradient-free threshold, not the spinodal at nonzero $\gamma$. The extended axes include the exact gray--blue intersection $(\xi,\gamma)=(1/4,1/4)$ and the red spinodal endpoint $(9/4,1/4)$.

\paragraph{Discussion and conclusions.}
The significance of the colloidal platform lies in both its different order parameter and its experimentally connected coefficients. Liquid-crystal treatments use orientational fields and coarse-grained elastic susceptibilities \cite{Englert2000,Selinger2022}, whereas block-copolymer theory uses a scalar composition field whose susceptibility contains chain connectivity \cite{Leibler1980,FredricksonHelfand1987}. Here the scalar dilation field couples directly to electrostatics, and the finite-range lattice supplies the positive $q^4$ contribution to $D_L$. The resulting kernel expresses the shell through $\lambda_D$, $K$, $\ell$, and $\xi$, without inserting a separate wave-vector-dependent susceptibility.

The distinction from the two most closely related stability analyses is explicit. The anisotropic theory addresses direction-dependent long-wavelength acoustic modes \cite{WuAnisotropic2026}. The gradient-free Gaussian theory addresses short-wavelength softening at $\xi=1$, with the lattice cutoff bounding the physical unstable band \cite{WuNonDLVO2026}. Here the positive lattice-derived $\kappa q^2$ term instead restores stability at large $q$ and creates an interior minimum. The spinodal therefore becomes $\xi_c=(1+\sqrt\gamma)^2$, the unstable interval is bounded at both ends, and the theory acquires a finite-$q$ shell with critical scattering and correlation poles. The three studies are thus successive analyses of acoustic anisotropy, gradient-free ultraviolet stability, and gradient-stabilized modulated order.

This construction provides a coordinated experimental program. Ionic strength changes $\lambda_D$ and $\kappa_0$; particle and ion properties enter $v_0$ and $n_0$; lattice interactions determine $K$ and $\ell$. Because these quantities enter $\xi$ and $\gamma$ in different combinations, measurements under several salt concentrations and particle conditions can constrain the same kernel. The onset period $L\approx2\pi\sqrt{\ell\lambda_D}$, the width law $\Delta q_{\rm FWHM}\propto(\xi_c-\xi)^{1/2}$, and the monotonic-to-oscillatory crossover provide independent observations that must be mutually consistent. Their combination can therefore distinguish the present electrostatic--elastic mechanism from a purely phenomenological finite-$q$ peak.

The construction complements Landau--Brazovskii descriptions of amphiphilic and colloidal systems \cite{Ciach2013} and studies of spherical geometry \cite{Lavrentovich2016}. Chiral magnets also select a finite wave vector through competing exchange and Dzyaloshinskii--Moriya interactions \cite{Bak1980,Muehlbauer2009}, although their fields and action differ from Eq.~\eqref{eq:action}. More broadly, the present kernel links electrolyte screening, lattice elasticity, and critical scattering within one scalar-field theory, making charged colloidal crystals a controlled setting for exploring how microscopic competing interactions generate modulated soft-matter order.

The Gaussian calculation identifies the soft shell. The quartic term obtained from the next order of $\cosh(g_1\phi+g_2\theta)$ has a positive local coefficient in the free-energy convention; its renormalization and shell fluctuations are required to determine the transition order \cite{Brazovskii1975,HohenbergSwift1995,HohenbergSwiftPreprint1995}. Within this framework, the microscopic kernel, its related scattering signatures, and its experimentally adjustable parameters support charged colloidal crystals as a third soft-matter Brazovskii platform.

\begin{acknowledgments}
H.W. gratefully acknowledges R. Podgornik for introducing him to the fascinating physics of long-range Coulomb interactions. This work is dedicated to his memory as a mentor and friend. H.W. is supported by the General Program of the National Natural Science Foundation of China under Grant No.~12374210 and by the Open Research Fund of Songshan Lake Materials Laboratory under Grant No.~2023SLABFN20.
\end{acknowledgments}

\end{document}